\documentclass[aps,prd,reprint,nofootinbib,longbibliography,superscriptaddress]{revtex4-1}

\usepackage{amssymb,amsmath,bm,natbib}
\usepackage[dvipsnames]{xcolor}
\usepackage[colorlinks = true,
            linkcolor = Maroon,
            urlcolor  = Maroon,
            citecolor = Maroon]{hyperref}
\usepackage{microtype}
\usepackage{graphicx}
\usepackage{xspace}
\usepackage{bm}
\usepackage{soul}

\newcommand{\ev}[1]{{\fontfamily{ptm}\selectfont #1}}

\begin{document}

\title{On the observation of the Migdal effect with neutral probes, or lack thereof}

\author{Angelo~Esposito}
\affiliation{Dipartimento di Fisica, Sapienza Universit\`a di Roma, Piazzale Aldo Moro 5, I-00185 Rome, Italy}
\affiliation{INFN Sezione di Roma, Piazzale Aldo Moro 5, I-00185 Rome, Italy}

\author{Andrea~Messina}
\affiliation{Dipartimento di Fisica, Sapienza Universit\`a di Roma, Piazzale Aldo Moro 5, I-00185 Rome, Italy}
\affiliation{INFN Sezione di Roma, Piazzale Aldo Moro 5, I-00185 Rome, Italy}

\author{Marco~Nardecchia}
\affiliation{Dipartimento di Fisica, Sapienza Universit\`a di Roma, Piazzale Aldo Moro 5, I-00185 Rome, Italy}
\affiliation{INFN Sezione di Roma, Piazzale Aldo Moro 5, I-00185 Rome, Italy}

\author{Stefano~Piacentini}
\affiliation{Gran Sasso Science Institute, Viale Francesco Crispi 7, I-67100 L'Aquila, Italy}
\affiliation{INFN Laboratori Nazionali del Gran Sasso, Via Giovanni Acitelli 22, I-67100 Assergi (L'Aquila), Italy}

\author{Stefano~Scacco}
\affiliation{Dipartimento di Fisica, Sapienza Universit\`a di Roma, Piazzale Aldo Moro 5, I-00185 Rome, Italy}
\affiliation{INFN Sezione di Roma, Piazzale Aldo Moro 5, I-00185 Rome, Italy}

\date{\today}

\begin{abstract}
  \noindent The MARVEL collaboration recently reported six events as the first observation of the Migdal effect induced by neutrons. Using simulations of the recoil tracks, we show that at least four of the six events are recoiling hydrogen nuclei. We then compare the data with several theory predictions, one of which includes a molecular correction for hydrogen, and some of which are independent of the composition and energy distribution of the recoil sample. All point the same way: the observed events are most likely not Migdal events, and their origin remains to be identified.

\end{abstract}

\maketitle

\section{Introduction}
\label{intro}

\noindent \raggedbottom In the last decade or so, the so-called Migdal effect has become a key phenomenon in the quest to discover dark matter in the lab. Indeed, traditional nuclear recoil experiments with noble gases have so far returned null results~\cite{DarkSide-50:2022qzh,PandaX:2024qfu,LZ:2024zvo,XENON:2025vwd},\footnote{The LZ collaboration has recently reported the observation of one unexplained event~\cite{LZ:2026axp}, attracting considerable attention. Were that to be confirmed, this picture would be drastically changed.} and their sensitivity is quickly approaching (or has already reached) the neutrino fog~\cite{OHare:2021utq,PandaX:2024muv,LZ:2025igz,XENON:2026smt}. The lowest dark matter mass that can be probed via elastic nuclear recoil is sharply set by the closed two-body kinematics combined with the experimental energy threshold. 

The Migdal effect~\cite{Migdal1939,Migdal:1941,Landau:1991wop} is that process where, following a release of energy and momentum to a nucleus, one of the electrons surrounding it ends up excited, possibly ionized. As such, it is an \emph{inelastic} process. In the context of direct dark matter detection, it has been leveraged to evade the elastic scattering constraints we just mentioned, thus extending the sensitivity of current and future experiments to sub-GeV dark matter masses~\cite{Ibe:2017yqa,Moustakidis:2005gx,Dolan:2017xbu,Essig:2019xkx,Bell:2019egg,Baxter:2019pnz,Liang:2019nnx,GrillidiCortona:2020owp,Liu:2020pat,Flambaum:2020xxo,Liang:2020ryg,Knapen:2020aky,Acevedo:2021kly,Wang:2021oha,Adams:2022zvg,Cox:2022ekg,Blanco:2022pkt,Berghaus:2022pbu,Li:2022acp,Herrera:2023xun,Bell:2023uvf,Maity:2024hzb,Kahn:2024nyv,Esposito:2025iry,Xu:2026acq,Berghaus:2026kmj,NellenMondragon:2026thr,LUX:2018akb,XENON:2019zpr,CDEX:2019hzn,COSINE-100:2021poy,DarkSide:2022dhx,EDELWEISS:2022ktt,SENSEI:2023zdf,PandaX:2023xgl,SuperCDMS:2023sql,DAMIC-M:2025luv}. Despite its relevance, the Migdal effect as induced by a neutral probe has never been observed. An attempt at detecting it in liquid xenon returned no events, in striking contrast with theory predictions~\cite{Xu:2023wev}, which have, however, been recently revised~\cite{Xu:2026migdal}. This lack of experimental evidence means that theory models cannot be validated, and detectors cannot be calibrated.

This state of affairs changed with the recent results published by the MARVEL collaboration~\cite{Yi:2026fmf}. They reported the observation of six Migdal events induced by neutrons of energy around $2.5$~MeV, impinging on a gas mixture of $40\%$ helium and $60\%$ dimethyl ether (DME, $\text{CH}_3\text{OCH}_3$). To identify these events, the collaboration reconstructed both the electron and nucleus outgoing tracks and, within a certain kinematic window, verified that they traced back to the same origin. While the nuclear recoil velocities probed by the experiment are too large to be directly relevant to dark matter direct detection, if confirmed, this result would nonetheless be a milestone.

Yet, in this work we argue that the MARVEL collaboration has likely not observed events due to the Migdal effect. First of all, we perform a novel analysis of the tracks of the six events reported by Ref.~\cite{Yi:2026fmf}. Comparing their observed lengths and visible energies with the distributions obtained via Monte Carlo simulations, we show that at least four out of six events correspond to hydrogens, while the remaining two are most likely light ions as well (hydrogen or helium). We then compare this with theory predictions. Our predictions differ substantially from those of Ref.~\cite{Yi:2026fmf}, both in the total number of events and in their distribution among ion species. We find that, for the exposure of~\cite{Yi:2026fmf}, the expected number of Migdal events is well below one, against six observed, and that the expected events are dominated by carbon and oxygen recoils. The second point is in strong tension with the observed tracks, at least four of which we find to be protons.

We support this conclusion with two arguments. One is an upper bound on the number of Migdal events from proton recoils. It uses only the largest Migdal probability that a proton can have, and depends neither on the species composition of the selected recoils nor on their energy distribution.
The other is a full calculation of the expected rate, which does assume something about the experimental conditions, but allows to compute both the total rate, as well as the partial contributions.

While this work was being prepared, Cox et al. published an independent determination of the same Migdal rate~\cite{Cox:2026ijt}, which largely agrees with ours. Our treatment, however, includes a correction to the isolated atom approximation---the one due to the distortion of the hydrogen electronic wave function. Although this does not cover all the possible corrections, it provides a reliable estimate of their overall importance.

\section{Identification of the tracks} \label{sec: tracks}

\noindent The fate of an ion moving in a gas depends on its velocity and atomic number, which together set its charge state and how it shares its energy between ionization and nuclear collisions. At equal energy, lighter ions typically produce longer, sparser tracks, with most of the energy released as ionization. Heavier ions produce shorter, denser tracks, and a larger fraction of their energy goes into nuclear recoils, producing no visible signal~\cite[e.g.,][]{sigmund2006particle,sigmund2014particle}.

We use this simple idea to assign the six observed events to a specific ion. The visible energy, $E_{\rm vis}$, associated with each measured track has been reported in~\cite{Yi:2026fmf}. Using the images reported there, we also determined the observed track lengths, $L_{\rm obs}$. The latter does not directly correspond to the actual length of the ion track inside the gas. The reason is threefold. First of all, because the detector is two-dimensional, the image is only projected onto its plane, and the track component along the drift direction is lost. Second, the ionization electrons diffuse while drifting to the amplification stage and the chip, making the track look thicker and longer than it is. Finally, four of the reported events (\ev{c}, \ev{d}, \ev{e} and \ev{f}, see Table~\ref{tab: tracks}) correspond to tracks that leave the visible portion of the detector. The observed length, in that case, corresponds to just a portion of the track. We report our results in Table~\ref{tab: tracks}, together with the description of the image recognition algorithm.

\begin{table}[t]
    \centering
    \begin{tabular}{ccc|ccc}
    \hline\hline
    Ev. & $L_{\rm obs} \; [\text{mm}]$ & $E_{\rm vis} \; [\text{keV}_{\rm ee}]$ & Ev. & $L_{\rm obs} \; [\text{mm}]$ & $E_{\rm vis} \; [\text{keV}_{\rm ee}]$ \\
    \hline
    \ev{a} & $[4.70,4.91]$ & $273.0 \pm 4.4$ & \ev{d}$^\dagger$ & $[4.06,4.29]$ & $215.9 \pm 3.9$ \\
    \ev{b} & $[2.53,2.76]$ & $256.3 \pm 4.3$ & \ev{e}$^\dagger$ & $[4.32,4.48]$ & $78.7 \pm 2.4$ \\
    \ev{c}$^\dagger$ & $[3.11,3.27]$ & $261.1 \pm 4.3$ & \ev{f}$^\dagger$ & $[4.43,4.63]$ & $83.3 \pm 2.4$ \\
    \hline\hline
    \end{tabular}
    \caption{Observed lengths and visible energies for the alleged Migdal events reported in~\cite{Yi:2026fmf}, as inferred from the publicly available figures. The reported range has been determined by counting the pixels of the readout chip (83~$\mu$m size) along the segment making up each track, excluding those attributed to the accompanying electron. The upper edge allows for one additional pixel at each end of the track. This is because, in Extended Data Figure~5 of~\cite{Yi:2026fmf}, the track endpoints overlap with a graphical box, which might hide an additional lit pixel. The lower edge accounts for discarding the pixels in the lowest intensity level of the color scale and for a one-pixel shift of the boundary between recoil and electron. Events marked with $^\dagger$ touch the border of the chip: for them, $L_{\rm obs}$ refers only to the visible portion of the track, and is a lower bound on its projected length. Events \ev{a} and \ev{b} are fully contained.
    }
    \label{tab: tracks}
\end{table}

The nature of the observed tracks can be determined by comparing $E_{\rm vis}$ and $L_{\rm obs}$ to their expected distributions for the different ion species which can recoil in the gas: hydrogen, helium, carbon, and oxygen. To do that, we develop a suitable Monte Carlo simulation - see Appendix~\ref{app: simulation} - which follows each recoiling nucleus from its production to its actual detection on the pixel chip. Nuclear recoils are generated by elastic scattering of $2.5$~MeV neutrons, using the known angular distributions~\cite{Brown:2018jhj}. Each recoil is then transported through the gas mixture, using a full TRIM simulation~\cite{ziegler1985stopping,Ziegler2010}. Finally, the ionization electrons produced along the motion are drifted, diffused and digitized on the 83~$\mu$m pixel grid. The track lengths and visible energies are then extracted from the simulated images. This is done with the same definitions of length and energy used on the publicly available figures of~\cite{Yi:2026fmf}.

The visible energy in the simulation is the energy that the recoil loses to the electrons of the gas, which is computed with SRIM, including secondary recoils. Converting this into the measured signal, however, involves a further assumption: that the average energy needed to free one electron from the gas is the same for a slow nucleus as for the electrons produced by the X-rays of the $^{55}$Fe source used to calibrate the detector~\cite{Yi:2026fmf}; for MeV $\alpha$ particles in molecular gases, the two differ by 5-10\%~\cite{ICRU31}. To account for the uncertainty of this modeling, we rescale all simulated visible energies by a common factor $\kappa$, with $\kappa=1$ corresponding to the SRIM prediction. The MARVEL collaboration also took the quenching of nuclear recoils from SRIM, with no further rescaling~\cite{Yi:2026fmf}.

\begin{figure}[t]
    \centering
    \includegraphics[width=\columnwidth]{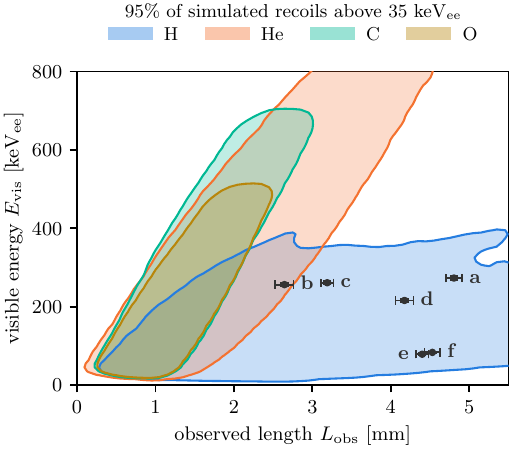}
    \caption{Contours containing 95\% of the simulated tracks; one for each of the four ion species. Only tracks with $E_{\rm vis} \geq 35 \text{ keV}_{\rm ee}$ are selected~\cite{Yi:2026fmf}. These are $3.4 \times 10^5$ hydrogens, $3.6 \times 10^5$ heliums, $5.5 \times 10^5$~carbons, and $5.4 \times 10^5$ oxygens. Observed length and visible energy are defined as described in the main text and Appendix~\ref{app: simulation}. The six observed events are also reported, with values as in Table~\ref{tab: tracks}, for $\kappa = 1$. The horizontal bars span the length ranges of the table; the uncertainties on $E_{\rm vis}$ are smaller than the markers.}
    
    \label{fig: contours}
\end{figure}

In Figure~\ref{fig: contours} we show the result for $\kappa=1$, compared to the six events.\footnote{A different value of $\kappa$ is equivalent to moving each event vertically to $E_{\rm vis}/\kappa$, i.e.~upwards for $\kappa<1$, at fixed track length.} Events \ev{a}, \ev{d}, \ev{e} and \ev{f} are compatible only with hydrogen. Indeed, an alternative interpretation in terms of helium would require values of $\kappa$ that are unreasonably small~\cite{ICRU31, Katsioulas:2021pux}: $\kappa \lesssim 0.35$ for events \ev{a} and \ev{d}, and $\kappa \lesssim 0.1$ for \ev{e} and \ev{f}. Event \ev{c} is also most likely a proton, although helium becomes allowed for a larger (but still unlikely) value of $\kappa \lesssim 0.7$. Event \ev{b}, instead, could be either a hydrogen or a helium: the population of observed lengths and visible energies does not tell them apart.

Crucially, \emph{none} of the tracks are reasonably compatible with carbon or oxygen. Specifically, events \ev{a}, \ev{d}, \ev{e} and \ev{f} are excluded by the length of their tracks alone. In our simulations, none of the $5.5\times10^5$ simulated carbon and $5.4\times10^5$ oxygen tracks has $L_{\rm obs}>3.5$ mm. Event \ev{b}, instead, could be compatible with carbon only if $\kappa \simeq 0.4-0.5$, which would be well below expectations, and it is not compatible with oxygen for any $\kappa$: only $7 \times 10^{-4}$ of the simulated oxygen tracks are as long. Event \ev{c} is not compatible with either for any $\kappa$: only $4 \times 10^{-5}$ of the simulated carbon tracks, and none of the oxygen ones, are as long. As we now discuss, this is strongly at odds with predictions.

\section{Migdal ionization rate} \label{sec: theory}

\noindent Given the momenta involved in the process, the Migdal probabilities can be, in most cases, reliably computed within the isolated atom approximation. For helium this is trivially so. For the DME molecule, instead, the approximation is a good one for the following reason. 
If after the collision the nucleus moves with velocity $\bm{v}_N = \bm{p}_N/m_N$, this imparts a momentum to the electron given by $\bm{q}_e = m_e \bm{v}_N = (m_e / m_N) \bm{p}_N$. For a neutron momentum $\bm p_n$, simple kinematics tells us that, at best, the momentum acquired by the nucleus is $p_N^{\rm max} = 2\, p_n m_N/(m_n + m_N)$, which happens for backwards scattering. The largest momentum transferred to the electron is then $q_e^{\rm max} = 2\, p_n \, m_e/(m_n + m_N)$. In units of the Bohr radius, $a_0$, this is
\begin{subequations}
\begin{align}
    q_e^{\rm max} \simeq{}& 1.2 / a_0 \,, \qquad \text{ for oxygen} \,, \\
    q_e^{\rm max} \simeq{}& 1.5 / a_0 \,, \qquad \text{ for carbon} \,.
\end{align}
\end{subequations}
The outgoing electrons selected in~\cite{Yi:2026fmf} have energies $5 \text{ keV} \leq E_e \leq 10 \text{ keV}$, corresponding to momenta $p_e \gtrsim 19/a_0$. In light of this, the outgoing electron acquires most of its momentum not from the moving nucleus, but rather from the momenta available in its initial bound state wave function. Momenta of such magnitude are produced at distances $r \lesssim 1/p_e \simeq 0.05 \, a_0$ from the nucleus. Of all the available initial electrons, the ones that mostly contribute to the Migdal events we are considering are therefore those whose wave function near the nucleus is the largest. These are the $1s$ ones, the so-called K-shell electrons. In a molecule, the innermost shells are essentially left unchanged by the chemical bonds, thus justifying the isolated atom approximation, as advertised. This is of course not true for hydrogen, which contributes to the bond with its only available shell, whose distortions cannot be completely neglected. We quantify this below.

Our methods largely follow Ref.~\cite{Cox:2026ijt}, with the notation of Ref.~\cite{Cox:2022ekg}; we only discuss what is new, the molecular correction for hydrogen which is the one instance where they can be relevant.

As we argued, high momentum electrons are generated from regions of the electronic wave functions close to a nucleus. For Coulombic interactions, the form of the wave function near a nucleus is (almost) universal. Since molecular effects are expected to be relevant just for hydrogen, we specify to that case, where the nucleus is a proton. If $\bm r$ is the position of the electron relative to the hydrogen nucleus, for small $r$ the molecular wave function looks like~\cite{Kato:1957bes}
\begin{align} \label{eq: psi(r)}
    \begin{split}
        \psi(\bm r) ={}& \psi(0) \! \left( 1 - \frac{|\bm r|}{a_0} \right) + {}\dots{} = \frac{\psi(0)}{\phi_{1s}(0)} \phi_{1s}(\bm r) + \dots .
    \end{split}
\end{align}
The dots stand for terms that are smaller and/or smoother than $r/a_0$. We also used the fact that, at first order, the hydrogen ground state wave function can be expanded as $\phi_{1s}(\bm r) = \phi_{1s}(0)(1 - r/a_0) + \dots$.

Since the electrons of interest have large momentum, the Migdal probability is controlled by the large-momentum limit of the Fourier transform of the molecular wave function. This is dominated by the transform of the leading nonanalyticity of $\psi$, which is what is found in Eq.~\eqref{eq: psi(r)}.

This allows to treat the high-energy behavior of molecular hydrogen Migdal effect as if it were a rescaled $1s$ orbital, with the rescaling factor $F$ being the ratio between the electronic densities of the molecule over that of an isolated hydrogen, evaluated at the position of the proton:

\begin{align} \label{eq:S:local}
    \frac{dP_{\rm H}}{d^3p_e}=F\,\frac{dP^{\rm atom}_{\rm H}}{d^3p_e} \,, \quad\; F=\frac{|\psi(0)|^2}{|\phi_{1s}(0)|^2} = \pi a_0^3 \, |\psi(0)|^2 \,,
\end{align}

We stress that this holds true strictly at leading order in the large-momentum expansion, and that we keep treating the final state as that of an isolated atom. We expect this to be a good approximation as long as the molecule fragments into ${\rm H}^+$, which is not yet rigorously proved.

To evaluate the Migdal probabilities for helium, carbon and oxygen, we use the bound and continuum electronic wave functions available in the Flexible Atomic Code~\cite{Gu:2008fac}. Hydrogen, instead, is treated differently, as we must make sure that the small-distance part of the wave function is captured accurately. The electron densities, evaluated at the position of the protons are computed with PySCF~\cite{Sun:2020jul}, which is improved by manually adding steep Gaussians to the orbitals. This is a well-assessed procedure, used to capture the singular behavior of Eq.~\eqref{eq: psi(r)}~\cite[e.g.,][]{helgaker1998basis}. More details on our numerical methods are found in Appendix~\ref{app: numerics}. Eventually, we find a rescaling factor $F = 1.49$. 

The total Migdal electron spectrum is now given by

\begin{align}
    \frac{dP}{dE_e} = \sum_A \frac{f_A}{\sigma_A} \int_{E_{\rm NR,A}^{\rm thr}}^{E_{\rm NR,A}^{\rm max}} dE_{\rm NR} \, \frac{d\sigma_A}{dE_{\rm NR}} \frac{dP_A}{dE_e} \,,
\end{align}

where $\sigma_A$ are the nuclear recoil cross sections as expected from standard free neutron--nucleus scattering, which we take from the ENDF/B-VIII.0 library~\cite{Brown:2018jhj}. The per-species probability $dP_A/dE_e$ is computed as in~\cite{Cox:2022ekg}. The fraction of species $A$ expected in the sample, $f_A$, is instead

\begin{align} \label{eq: fA fractions}
    f_A = \frac{n_A \, \sigma_A}{\sum_B n_B \, \sigma_B} \,.
\end{align}

Finally, $E_{\rm NR,A}^{\rm max} = 4 m_A m_n E_n / (m_A+m_n)^2$ is the highest recoil energy kinematically allowed by the scattering with an incident neutron of energy $E_n$. The lowest possible recoil energy $E_{\rm NR,A}^{\rm thr}$ is, instead, set by the experimental threshold of $35 \text{ keV}_{\rm ee}$. To convert this into nuclear recoil energies we re-evaluated the quenching factors for the He:DME mixture using SRIM~\cite{Ziegler2010}. At $35 \text{ keV}_{\rm ee}$, these turn out to be 0.98, 0.90, 0.76, and 0.72 for, respectively, hydrogen, helium, carbon and oxygen.

\begin{figure}[t]
\centering
\includegraphics[width=\columnwidth]{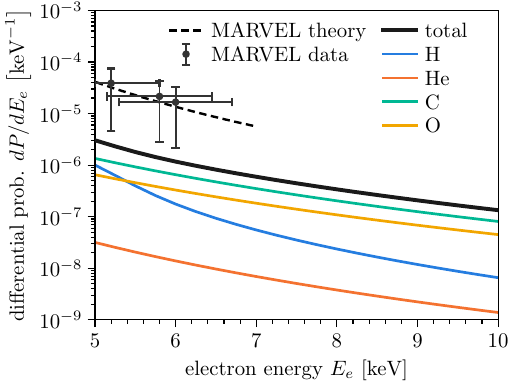}
\caption{Migdal electron spectrum in the laboratory frame for the He:DME mixture used by the MARVEL collaboration, integrated over nuclear recoils above threshold. We report both the total, as well as the partial contributions due to the different ion species. The hydrogen curve includes the molecular rescaling factor $F=1.49$. The dashed line and the points are the prediction and measurement of Ref.~\cite{Yi:2026fmf}, digitized from their Extended Data Figure~1e.
}
\label{fig:S:spectrum}
\end{figure}

Our results, compared with MARVEL data~\cite{Yi:2026fmf}, are shown in Figure~\ref{fig:S:spectrum}. For the exposure of Ref.~\cite{Yi:2026fmf} we predict a total of $0.43$ Migdal events: $0.23$ from carbon, $0.12$ from oxygen, $0.07$ from hydrogen, and $<0.01$ from helium. Our results agree with those of Ref.~\cite{Cox:2026ijt} within $4\%$. The discrepancy is mainly due to the molecular correction to the hydrogen electronic wave function, which increases the hydrogen spectrum by 50\% and the total number of events by 4\%. Other minor differences come from our $1s$ orbitals, evaluated with a local exchange potential within FAC, our use of the Lorentz boost instead of the Galilean one of Ref.~\cite{Cox:2026ijt}, and a slightly different hydrogen mass.

As already observed in Ref.~\cite{Cox:2026ijt}, the main difference with what predicted by the MARVEL collaboration is in the hydrogen spectrum, which is more than an order of magnitude larger than it should be.

\vspace{1em}

One might object that the predictions we just made rely on two assumptions about the nuclear recoils. First, that the composition of the selected sample is as in Eq.~\eqref{eq: fA fractions}. Second, that the nuclear recoil distribution is $\rho_A \equiv (1/\sigma_A) \, d\sigma_A/dE_{\rm NR}$, with $\sigma_A$ the free neutron--nucleus cross section. 
Realistically, the fraction of type-$A$ ions contained in the experimentally selected sample is

\begin{align}
    f_A^{\rm exp} = \frac{n_A \, \sigma_A \, \bar\varepsilon_A^{\rm NR}}{\sum_B n_B \, \sigma_B \, \bar\varepsilon_B^{\rm NR}} \,,
\end{align}

where $\bar\varepsilon_A^{\rm NR} \equiv \int dE_{\rm NR} \, \rho_A(E_{\rm NR}) \, \varepsilon_A^{\rm NR}(E_{\rm NR})$, and $\varepsilon_A^{\rm NR}(E_{\rm NR})$ is the nuclear recoil selection efficiency of the species $A$. This is the probability that a nuclear recoil of species $A$ and energy $E_{\rm NR}$ is included in the selected recoils. The equation above reduces to Eq.~\eqref{eq: fA fractions} when the average efficiency is independent of the species, $\bar\varepsilon_A^{\rm NR} = \bar\varepsilon^{\rm NR}$. As far as the recoil energy distribution is concerned, instead, one should consider the actual distribution in the sample:

\begin{align} \label{eq: rhoAexp}
    \rho_A^{\rm exp}(E_{\rm NR}) = \frac{\rho_A(E_{\rm NR}) \, \varepsilon_A^{\rm NR}(E_{\rm NR})}{\int dE^\prime_{\rm NR} \, \rho_A(E^\prime_{\rm NR}) \, \varepsilon_A^{\rm NR}(E^\prime_{\rm NR})} \,,
\end{align}

which reduces to the $\rho_A$ used in our computation only if, for $E_{\rm NR} \geq E_{\rm NR,A}^{\rm thr}$, the efficiency is independent of energy, $\varepsilon_A^{\rm NR}(E_{\rm NR}) = \varepsilon_A^{\rm NR}$.
These are the (somewhat unavoidable) assumptions implicitly made in Refs.~\cite{Yi:2026fmf,Cox:2026ijt}, and by us. Yet, in reality, they are likely violated to some degree, and have not been tested against data. 

There is a simple argument that, although it does not say anything about the total expected Migdal rate, does not depend on any of these assumptions, and it is still in strong tension with the Migdal interpretation of the observed events. The actual number of expected hydrogens is

\begin{align}
    N_H = N_{\rm NR} \, f_H^{\rm exp} \, \varepsilon^e_H \int dE_{\rm NR} \, \rho_H^{\rm exp} (E_{\rm NR}) \, P_H(E_{\rm NR}) \,,
\end{align}

where $N_{\rm NR} \simeq 8.17 \times 10^5$ is the total number of selected recoil tracks, and $\varepsilon_H^e \simeq 0.144$ the selection efficiency of the electron tracks, as reported in Ref.~\cite{Yi:2026fmf}. Now, surely $f_H^{\rm exp} \leq 1$ and $P_H(E_{\rm NR}) \leq P_H^{\rm max}$. Since $\rho_H^{\rm exp}$ in Eq.~\eqref{eq: rhoAexp} is normalized to unity, we deduce that

\begin{align}
    N_H \leq N_{\rm NR} \, \varepsilon_H^e \, P_H^{\rm max} \simeq 0.68 \,.
\end{align}

Here $P_H^{\rm max} \equiv P_H(E_{\rm NR,H}^{\rm max}) \simeq 5.8 \times 10^{-6}$ has been computed from the integral of $dP_H/dE_e$ evaluated at $E_{\rm NR,H}^{\rm max} = 2.5$~MeV, including the molecular correction. 

Thus, without assuming anything about the population and recoil energy distribution of the sample, the predictions are still strongly in tension with the observation of at least four hydrogen tracks. In fact, even considering the reported background of 0.23 events~\cite{Yi:2026fmf}, the probability of observing at least four hydrogen events, as found by our analysis of the tracks, is at most $1.4 \times 10^{-2}$. 

We also note that $\varepsilon^e_H \simeq 0.144$ is likely an overestimate. It was obtained in Ref.~\cite{Yi:2026fmf} as an average over simulated electrons with energies between 5 and 10~keV. However, the Migdal electrons emitted by hydrogens are expected to largely deviate from the average value. Even at the largest possible nuclear recoil energy, in fact, the emitted electrons have energies just above threshold (about $80\%$ of them have $E_e < 6$~keV), and they are emitted preferentially close to the proton direction. Before accepting an electron, the track selection algorithm described in Ref.~\cite{Yi:2026fmf} erases the nuclear track pixels, within four standard deviations from the main track itself. In this case, most of the electrons we just described are expected to be lost with erasing. Quantifying this reduction in efficiency requires the full reconstruction chain of the experiment, and we leave this analysis to future work.

\section{Outlook}

\noindent The claimed observation of six Migdal effect events reported by the MARVEL collaboration~\cite{Yi:2026fmf} would be a groundbreaking result for the field of direct dark matter detection. We argued, however, that this is likely not the case. We reconstructed the nature of the observed tracks and identified at least four of them as hydrogen, and the remaining two as most likely light ions. This contradicts a number of theory predictions, including those presented in~\cite{Cox:2026ijt}, and leaves the origin of the observed events as an open question. To conclude, since most of the open issues, both in the analysis of Ref.~\cite{Yi:2026fmf} and in the theory predictions, are tied to the presence of hydrogen in the gas, it would be valuable to repeat the measurement with a hydrogen-free gas mixture.

\begin{acknowledgements}
    \noindent We are grateful to Giovanni~Grilli~di~Cortona for collaboration at the early stages of this project. AE acknowledges support from the Italian Ministero dell'Universit\`a e della Ricerca (MUR) through the Fondo Italiano per la Scienza (FIS~2) Starting Grant project LEAPS (CUP: B53C25003020001), D.D.~n.~1567 of 22/10/2025.
\end{acknowledgements}

\section*{Data availability}
Some of the data that support the findings of this article are openly
available~\cite{Piacentini:trim_simulation}. The codes used for the calculation of the Migdal probabilities cannot be made publicly available because they are part of a larger code base used in ongoing work. The data are available upon reasonable request from the authors.

\section*{AI Use Disclosure}
AI Use Disclosure. The authors used Claude (Anthropic; models Opus 5.5 and Fable 5.2) to assist in writing the code for the track simulation, the image analysis of the public figures, the numerical evaluation of the Migdal probabilities, and in revising parts of the text. The authors ran all code themselves and validated the results against independent checks: SRIM range tables, a second atomic-structure code, the H$_2$ photoabsorption measurement, and the results of Ref.~\cite{Cox:2026ijt}. All text was reviewed and edited by the authors, who take full responsibility for the content.

\appendix

\section{The tracks Monte Carlo simulation} \label{app: simulation}
\noindent The simulation used in Section~\ref{sec: tracks} consists of three steps: the generation of the nuclear recoils, their transport through the gas, and the formation of the image on the pixel chip, from which $L_{\rm obs}$ and $E_{\rm vis}$ are measured. We describe them in turn, in the following.

\paragraph{Generation of the recoils.} \label{app: generation}

\noindent We considered the elastic scattering of neutrons of energy $E_n = 2.5$~MeV on the four species $A = \text{H}$, He, C and O. A nucleus of mass $m_A$ recoils with energy $E_{\rm NR} = E_{{\rm NR},A}^{\rm max} \, (1-\mu)/2$, where $\mu$ is the cosine of the scattering angle in the center-of-mass frame, and

\begin{align} \label{eq: Emax}
    E_{{\rm NR},A}^{\rm max} = \frac{4 \, m_n \, m_A}{(m_n + m_A)^2} \, E_n
\end{align}

is the largest possible recoil energy, as reported in Table~\ref{tab: ranges}. We sampled $\mu$ from the angular distributions of the corresponding nuclear scatterings at energy $E_n$, as provided by the ENDF/B-VIII.0 library~\cite{Brown:2018jhj}.
We then generated recoils with $E_{\rm NR} > 30$~keV, since softer ones do not pass the selection on the visible energy applied below.

The angle $\theta$ between the recoil and the incoming neutron follows from two-body kinematics, $\cos\theta = (E_{\rm NR}/E_{{\rm NR},A}^{\rm max})^{1/2}$, while the azimuth around the neutron direction is uniform. The neutrons travel parallel to the readout plane. As detailed in Ref.~\cite{Yi:2026fmf}, the chip is made of $72 \times 72$ pixels of 83~$\mu$m, and it is therefore about 6~mm wide. It sits at the center of the base of the gas volume, a cylinder $27.5$~mm in diameter and $14$~mm high, the latter being the drift length. Since, in a Migdal candidate, the point where the recoil and the electron tracks intersect must be in the image, we only simulated the part of the gas that lies above the chip, distributing the interaction points uniformly.

\paragraph{Transport in the gas} \label{app: transport}

\noindent We then transported each recoil using TRIM~\cite{ziegler1985stoppingsolid,Ziegler2010}, in its SRIM-2013 version. TRIM follows an ion through a sequence of binary collisions with the atoms of the medium. The deflection of the ion and the energy it transfers to the struck atom are computed from a screened Coulomb potential, with the impact parameter and the species of the atom chosen at random. Between two collisions the ion moves along a straight line and loses energy to the electrons of the medium, according to the SRIM electronic stopping power. The code thus reproduces not only the mean range of the ion, but also its fluctuations and the deviations of the trajectory from a straight line. Both are sizable for carbon and oxygen, which lose a non-negligible part of their energy in nuclear collisions, rather than ionization.

The medium is described as a gas of H, He, C and O atoms in the proportions $3.6 : 0.4 : 1.2 : 0.6$, as appropriate for a mixture of 40\% helium and 60\% DME. We set its density to $\rho = 0.963$~mg/cm$^3$, which corresponds to the pressure of 0.8~atm and the temperature of 23~$^\circ$C reported in Ref.~\cite{Yi:2026fmf}. The stopping power of the medium is the sum of those of its constituents following Bragg's rule~\cite{bragg1905xxxix}, with no correction for the chemical bonds. TRIM followed each ion collision by collision, and the atoms it struck, the secondary recoils, were recorded but not transported: we treated them separately, as described in the next paragraph. For every ion we stored the point where it stops and its trajectory, namely its position and electronic stopping power at points separated by an energy loss of about 5~keV for C and O, 20~keV for He and 40~keV for H. For C and O we also stored the list of collisions, each with its position, the species of the struck atom and the energy $T$ transferred to it.

Rather than running TRIM for every recoil energy, we simulated $10^5$ ions per species at the endpoint energy, $E_{{\rm NR},A}^{\rm max}$. We then obtained a recoil of lower energy, $E_{\rm NR}$, from one of these trajectories, by keeping the part that follows the point where the ion has slowed down to $E_{\rm NR}$, allowed by the assumption that the transport has no memory. In fact, in a homogeneous medium the fate of an ion depends only on its current energy, and not on how this was reached. We moved the selected part to the interaction point and rotated it, so that its initial direction was the one dictated by kinematics, and we sampled the azimuthal angle uniformly, since in an isotropic medium the sideways deviations of the ion have no preferred direction. Finally, we cut the trajectory where the ion left the gas, that is at the readout plane, at the cathode or at the lateral wall. In order to improve the statistics of the sample, the number of recoils we generated was larger than the number of TRIM trajectories, so that each trajectory provided several of them, between three and six. Each of these recoils had its own energy, direction and interaction point. Two recoils obtained from the same trajectory therefore share the path of the ion below the lower of their two energies, but they were placed, oriented and imaged independently.

\begin{table}[t]
    \centering
    \begin{tabular}{ccccc}
    \hline\hline
    Ion & $E_{{\rm NR},A}^{\rm max} \; [\text{keV}]$ & $\langle R \rangle \; [\text{mm}]$ & $\sigma_R \; [\text{mm}]$ & $R_{\rm max} \; [\text{mm}]$ \\
    \hline
    H  & 2500 & 105 & 1.8  & 113 \\
    He & 1608 & 7.49  & 0.15 & 7.94  \\
    C  & 715  & 2.01  & 0.13 & 2.41  \\
    O  & 558  & 1.57  & 0.14 & 1.96  \\
    \hline\hline
    \end{tabular}
    \caption{Recoils at the endpoint energy, Eq.~\eqref{eq: Emax}, simulated with TRIM in the gas mixture. Here $R$ is the distance between the starting point of the ion and the point where it stops; we report its mean, its standard deviation and the largest value found among $10^5$ ions.}
    \label{tab: ranges}
\end{table}

The ranges at the endpoint energies are reported in Table~\ref{tab: ranges}.  
Hydrogen and helium nuclei travel farther than the width of the chip as soon as their energy exceeds about $0.43$~MeV and $1.3$~MeV, respectively.

\paragraph{Secondary recoils} \label{app: secondaries}

\noindent A carbon or oxygen recoil can transfer a sizable energy to an atom of the gas. The struck atom ionizes in turn and, if it is a light one, it can stop farther from the interaction point than the primary. For C and O we therefore added to each trajectory all the secondary recoils with $T > 2$~keV. A secondary recoil of species $B$ and energy $T$ is itself a recoil of that species, and we simulated it in the same way as the primaries: we therefore sampled one of the TRIM trajectories of species $B$, and kept the part that follows the point where that ion has slowed down to $T$. We attached it to the collision point, at an angle $\varphi$ from the direction of the primary, with a random orientation around it. The angle is given by $\cos\varphi = (T/T_{\rm max})^{1/2}$, with $T_{\rm max} = 4 \, m_A m_B \, E / (m_A + m_B)^2$ and $E$ the energy of the primary before the collision.

\noindent Secondary recoils added a few percent to the ionization of carbon and oxygen recoils: 2\% and 5\%, respectively, at the endpoint energy, and more at lower energies. Protons and helium nuclei undergo far fewer nuclear collisions, and for them we did not include secondary recoils.

\paragraph{Image formation and observables} \label{app: image}

\noindent We obtained the energy that an ion loses to electrons along each step of its trajectory from the electronic stopping power recorded by TRIM. We converted it into a number of ionization electrons, drawn from a Poisson distribution whose mean is that energy divided by the mean energy spent per ionization electron $W \simeq26$~eV. Each electron drifts to the readout plane, and in doing so it is displaced, parallel to the plane, by a Gaussian of width

\begin{align} \label{eq: diffusion}
    \sigma(z) = \sigma_{\rm max} \, \sqrt{\frac{z}{14 \text{ mm}}} \,,
\end{align}

where $z$ is the height above the readout plane at which the electron is produced, and we took $\sigma_{\rm max} = 0.14$~mm. Here, we neglected the spread that the electrons acquire after the drift, in the channels of the GMCP (Gas Micro Channel Plate) and in the 3 mm induction gap below it. With $\sigma_{\rm max} = 0.14$ mm the root-mean-square width over the drift is 0.10 mm, as observed for the recoil tracks in the public data, so that a constant term would change $\sigma$ by less than a pixel. 

We then collected the electrons on the grid of pixels, and considered a pixel as lit if it received at least one of them. Among the lit pixels we selected the largest connected cluster, where two pixels are connected if they share a side or a corner. The observed length, $L_{\rm obs}$, is the extent of this cluster along its principal axis, while the visible energy, $E_{\rm vis}$, is the charge of the cluster multiplied by $W$. Finally, we further smeared it with a Gaussian of width $\sigma_E = 0.27 \, (E_{\rm vis}/\text{keV}_{\rm ee})^{1/2}~\text{keV}_{\rm ee}$, which reproduces the uncertainties of Table~\ref{tab: tracks}. 

As in Ref.~\cite{Yi:2026fmf}, we kept the events with $E_{\rm vis} \geq 35~\text{keV}_{\rm ee}$. This left between $3.4$ and $5.5 \times 10^5$ events per species. Their image touched the border of the chip in 84\%, 59\%, 41\% and 36\% of the cases for hydrogen, helium, carbon and oxygen, respectively.

\section{Numerical determination of the Migdal probabilities} \label{app: numerics}

\noindent Three inputs are needed to evaluate the expected Migdal probabilities: the atomic orbitals to be used for all atoms but hydrogen, the hydrogen probability, and the factor $F$ of Eq.~\eqref{eq:S:local}.

For helium, carbon and oxygen we take bound and continuum orbitals from the Flexible Atomic Code (FAC)~\cite{Gu:2008fac}. FAC solves the radial Dirac equation in a single local central potential, which gets different contributions. One is simply the nuclear attraction, another is the self-consistent screening of the electrons, and the last is the exchange potential taken in the local approximation for the exchange (Dirac--Fock--Slater). To estimate the error of this last approximation, we repeated the calculation with the orbitals taken from DBSR\_HF~\cite{Zatsarinny:2016dbsr}, which expands $P$ and $Q$ on a basis of B-splines and solves the Dirac--Hartree--Fock equations with the exact nonlocal exchange. The two results agree within $2\%$ for the $1s$ shells, which carry $70$--$95\%$ of the probability of each species in the selected window, and within $10\%$ for the $n=2$ shells. For atomic hydrogen we use the exact relativistic wavefunctions~\cite{Greiner:1997xwk}.

As already commented in the main text, the electronic density evaluated at the position of the protons contained in the DME molecule is computed with PySCF~\cite{Sun:2020jul}. The latter expands the molecular orbitals in Gaussian functions centered on the nuclei, solves the Hartree--Fock equations, and then adds electron correlation with coupled-cluster theory (CCSD). However, Gaussians have no cusps. As we explained in Section~\ref{sec: theory}, our effect is dominated by the nonanalyticity of the wave function when evaluated near the position of the proton. For this reason, we add steep $s$ functions to the cc-pVTZ basis we use to describe the hydrogen electronic wave function. At the equilibrium geometry, we find a rescaling factor~\eqref{eq:S:local} $F=1.498$ for the two hydrogens lying in the C--O--C plane, and $F=1.494$ for the other four. 

Finally, we further validated Eq.~\eqref{eq:S:local} by testing it on the H$_2$ molecule. Indeed, the same ratio of densities controls the photoabsorption cross section of H$_2$ at high energies~\cite{Cooper:1974h2}. With the same procedure we just described, we obtain $\sigma_{{\rm H}_2}/\sigma_{\rm H} = 2.83$, against the measured $2.88\pm0.16$ at $5.41$~keV and $2.90\pm0.14$ at $8.39$~keV~\cite{Crasemann:1974h2}.

\bibliography{biblio.bib}

\end{document}